\documentclass{appolb}
\usepackage{graphicx}
\usepackage{amsmath,amssymb}

\begin{document}

\title{Hybrid spin-dependent and hybrid-quarkonium mixing potentials at large quark-antiquark separations from lattice gauge theory%
\thanks{Presented at the XVII Conference on Quark Confinement and the Hadron Spectrum (QCHS 2026), Wroc{\l}aw, Poland, 29 June to 4 July 2026.}%
}

\author{Vilija de Jonge, Marc Wagner
\address{Institut f\"ur Theoretische Physik, Goethe-Universit\"at Frankfurt am Main, Max-von-Laue-Stra{\ss}e 1, D-60438 Frankfurt am Main, Germany, and Helmholtz Research Academy Hesse for FAIR, Campus Riedberg, Max-von-Laue-Stra{\ss}e 12, D-60438 Frankfurt am Main, Germany}
\\[0.5mm]
{Paul P\"utz, Antonio Vairo
\address{Technical University of Munich, TUM School of Natural Sciences, Physics Department, James-Franck-Stra{\ss}e 1, 85748 Garching, Germany}
}
}

\maketitle

\begin{abstract}
We present SU(3) lattice gauge theory results for the hybrid spin-dependent and hybrid-quarkonium mixing potentials at first order in the inverse heavy quark mass, i.e.\ at order $1/m_Q$, obtained at a single lattice spacing and four gradient flow times. Our results extend to around 1.25 fm, more than twice as far as in previous work, close to the region where effective string theory predictions are expected to be valid. Their flow time dependence is rather mild.
\end{abstract}

\section{Introduction}
\label{sec:introduction}

Heavy hybrid mesons consist of a quark-antiquark pair $\bar Q Q$ ($Q = c, b$) and gluons, which contribute non-trivially to the quantum numbers $J^{PC}$. Hybrid mesons and conventional quarkonia can have the same $J^{PC}$ and mix in such cases. Both can be studied systematically with the Born-Oppenheimer effective field theory (BOEFT) \cite{Berwein:2015vca,Brambilla:2017uyf,Soto:2020xpm,Berwein:2024ztx}, in which quark-antiquark potentials, computed with lattice gauge theory for static quarks, enter coupled-channel Schr\"odinger equations for the heavy quarks. At leading order, these are the ordinary and hybrid static potentials, which are labeled by quantum numbers $\Lambda_\eta^\epsilon$ \cite{Capitani:2018rox,Schlosser:2021wnr}. At order $1/m_Q$, where $m_Q$ denotes the heavy quark mass, four further potentials are particularly relevant for hybrid mesons, the hybrid spin-dependent potentials $V_{11}^{sa}$ and $V_{10}^{sb}$ \cite{Brambilla:2018pyn,Brambilla:2019jfi,Soto:2023lbh} and the hybrid-quarkonium mixing potentials $V_{\Sigma_u^-}^{\text{mix}}$ and $V_{\Pi_u}^{\text{mix}}$ \cite{Oncala:2017hop}.

The first lattice computation of these potentials \cite{Schlosser:2025tca} was exploratory and used a rather small volume with spatial extent $1.2 \, \text{fm}$, which restricted the quark-antiquark separation to $r \lesssim 0.5 \, \text{fm}$. Heavy hybrid mesons, however, are expected to have a size of around $1 \, \text{fm}$ or larger \cite{Capitani:2018rox} and, thus, require these potentials at least up to such separations. In this work, we present results up to $r \approx 1.25 \, \text{fm}$ from a single gauge link ensemble with a significantly larger volume.\footnote{These are the results presented at the XVII Conference on Quark Confinement and the Hadron Spectrum (QCHS 2026; 29 June to 4 July 2026). Meanwhile, they have been complemented by preliminary results at a second, finer lattice spacing, which were presented at the 43rd International Symposium on Lattice Field Theory (Lattice 2026; 26 July to 1 August 2026) and are already available in Ref.\ \cite{deJonge:2026pos}.}

\section{The four potentials at order $1/m_Q$}
\label{sec:potentials}

The four potentials are related to specific matrix elements of the chromomagnetic field \cite{Oncala:2017hop,Soto:2020xpm,Schlosser:2025tca}, where the bra and ket states contain a static quark at $(0,0,+r/2)$ and a static antiquark at $(0,0,-r/2)$. On the lattice, at lattice spacing $a$ and gradient flow time $t_f$, the potentials are defined as
\begin{equation}
\label{eq:matrix-elements}
\begin{aligned}
V_{11}^{sa}(r,t_f,a) &= i \langle 0,\Pi_u^- | g B_z(-r/2) | 0,\Pi_u^+ \rangle(r) , \\
V_{10}^{sb}(r,t_f,a) &= i \langle 0,\Sigma_u^- | g B_y(-r/2) | 0,\Pi_u^+ \rangle(r) , \\
m_Q V_{\Sigma_u^-}^{\text{mix}}(r,t_f,a) &= (i/2) \langle 0,\Sigma_g^+ | g B_z(-r/2) | 0,\Sigma_u^- \rangle(r) , \\
m_Q V_{\Pi_u}^{\text{mix}}(r,t_f,a) &= (i/2) \langle 0,\Sigma_g^+ | g B_x(-r/2) | 0,\Pi_u^+ \rangle(r) .
\end{aligned}
\end{equation}
Here, $|0,\Sigma_g^+ \rangle$ identifies the (static) quarkonium state, and $| 0,\Pi_u^\pm \rangle$ and $| 0,\Sigma_u^- \rangle$ the lowest (static) hybrid states, whose phases are fixed as in Ref.\ \cite{Schlosser:2025tca}. The field $g B_k(-r/2)$ denotes the $k$th component of the chromomagnetic field at the antiquark position.

 Without gradient flow \cite{Luscher:2010iy}, the matrix elements in Eq.\ (\ref{eq:matrix-elements}) would diverge in the continuum limit. At finite flow time $t_f$, they are finite. The limits $a \rightarrow 0$ and $t_f \rightarrow 0$ together with multiplication by perturbatively known matching coefficients, first to the $\overline{\text{MS}}$ scheme \cite{Brambilla:2023vwm,delaCruz:2024cix} and then to a specific heavy quark mass \cite{Eichten:1990vp}, lead to finite and scheme-independent potentials, which can be used in the Schr\"odinger equations of the BOEFT (see Ref.\ \cite{deJonge:2026pos} for details and Ref.\ \cite{Eichberg:2026} for a detailed discussion in the context of quarkonium potentials). As a side effect, gradient flow, which smooths the gauge field over regions with radius $r_f = \sqrt{8 t_f}$, suppresses ultraviolet fluctuations and, thus, drastically reduces statistical errors. 

\section{Lattice setup and numerical results}
\label{sec:results}

We generate $3675$ gauge link configurations for pure $SU(3)$ gauge theory with the standard Wilson plaquette action at $\beta = 6.020$ on a lattice with $48^4$ sites, using the CL2QCD software package \cite{Philipsen:2014mra}. To introduce physical units, we set the Sommer scale to $r_0 = 0.5 \, \text{fm}$ and use Eq.\ (2.6) of Ref.\ \cite{Necco:2001xg}. This gives $a = 0.0900 \, \text{fm}$ and a spatial extent of $4.32 \, \text{fm}$ (compared to $1.2 \, \text{fm}$ in the exploratory study of Ref.\ \cite{Schlosser:2025tca}).

The matrix elements in Eq.\ (\ref{eq:matrix-elements}) can be extracted from ratios of Wilson loops with and without a chromomagnetic field insertion at large temporal extents \cite{Schlosser:2025tca,deJonge:2026pos}. We compute these ratios at the four flow times $t_f/a^2 = 0.2, 0.3, 0.4, 0.5$, corresponding to flow radii $r_f = 0.114, 0.139, 0.161, 0.180 \, \text{fm}$. For technical details we refer to Ref.\ \cite{deJonge:2026pos}.

\begin{figure}[htb]
\centerline{\includegraphics[width=11.3cm]{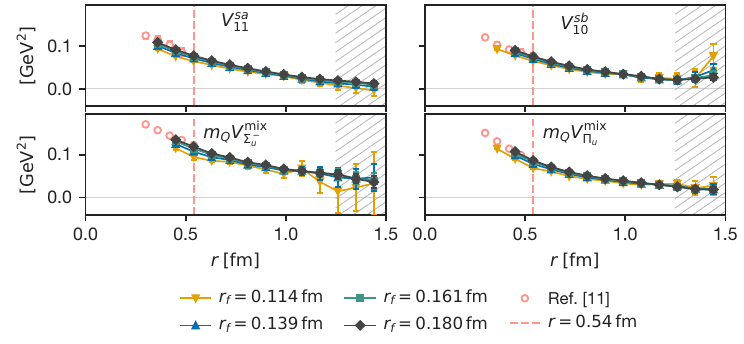}}
\caption{ The four potentials of Eq.\ (\ref{eq:matrix-elements}) at $a = 0.0900 \, \text{fm}$ for four flow radii and results from Ref.\ \cite{Schlosser:2025tca} ($a = 0.060 \, \text{fm}$, $r_f = 0.108 \, \text{fm}$). Data points at $r > 1.25 \, \text{fm}$ (hatched regions) might contain sizable systematic errors.}
\label{fig:potentials}
\end{figure}

Fig.\ \ref{fig:potentials} shows our results for $V_{11}^{sa}$, $V_{10}^{sb}$, $m_Q V_{\Sigma_u^-}^{\text{mix}}$ and $m_Q V_{\Pi_u}^{\text{mix}}$. They extend up to $r \approx 1.25 \, \text{fm}$, which more than doubles the previously available maximum separation of $0.54 \, \text{fm}$ \cite{Schlosser:2025tca} (dashed lines). Results at separations larger than $1.25 \, \text{fm}$ (hatched regions) have to be treated with caution, because the statistical precision rapidly deteriorates and they depend strongly on the temporal fit ranges. The flow time dependence is rather mild. At smaller separations between $0.35$ and $0.65 \, \text{fm}$, where it is strongest, the results for the smallest and the largest flow radius differ, after multiplication with $1/m_Q$, by up to almost $20 \, \text{MeV}$ for charm quarks and by a third of that for bottom quarks. Thus, we expect that a reliable $t_f \rightarrow 0$ extrapolation is possible in the near future.

At sufficiently large separations, the potentials can be described by effective string theory \cite{Luscher:2004ib}. The corresponding expressions for $V_{11}^{sa}$ and $V_{10}^{sb}$ \cite{Soto:2023lbh} and for $V_{\Sigma_u^-}^{\text{mix}}$ \cite{Oncala:2017hop}, however, have a sign ambiguity, which the data of Ref.\ \cite{Schlosser:2025tca} could not resolve. Our results come close to the region of validity of these expressions and essentially resolve the sign ambiguities \cite{TalksQCHS2026}. Consequently, they constrain the potentials used in BOEFT at large separations.

\textbf{Acknowledgements:} We are particularly grateful to Carolin Schlosser, who shared her codes from the exploratory study of Ref.\ \cite{Schlosser:2025tca}. We also thank N.~Brambilla, R.~Bruschini, M.~Eichberg, A.~Mohapatra and J.~Soto for useful discussions. We acknowledge funding by the Deutsche Forschungsgemeinschaft (DFG, German Research Foundation) -- project number\linebreak 550503820. The authors gratefully acknowledge the computing time provided to them at the NHR Center NHR@SW at Goethe University Frankfurt (project number 26459). This is funded by the Federal Ministry of Education and Research, and the state governments participating on the basis of the resolutions of the GWK for national high performance computing at universities (\texttt{www.nhr-verein.de/\allowbreak unsere-partner}).

\end{document}